\documentclass[10pt]{article}
\usepackage[letterpaper]{geometry}
\usepackage{hicss}
\usepackage{times}
\usepackage[none]{hyphenat}
\usepackage{url}
\usepackage[normalem]{ulem}
\usepackage{latexsym}
\usepackage[hidelinks]{hyperref}
\usepackage{indentfirst}
\usepackage{graphicx}
\usepackage{subcaption}
\usepackage{cleveref}
\usepackage{multirow}
\usepackage{float}
\usepackage{siunitx}
\usepackage{booktabs}
\usepackage{tabularx}
\usepackage{csquotes}
\usepackage{calc}
\usepackage{dblfloatfix}
\graphicspath{{figures/}}
\usepackage[
style=apa,
natbib=true,
]{biblatex}
\title{Beyond Heatmaps: Evaluating More Effective Feature Interaction Visualizations for Generalized Additive Models}

\author{Nico Hambauer \\
 University of Regensburg \\
 {\underline{nico@hambauer.de}}
 \And
 Julian Rosenberger \\
 University of Regensburg \\
 {\underline{julian.rosenberger@ur.de}}
 \And
 Maximilian Veitl \\
 University of Regensburg \\
 {\underline{max.veitl@gmail.com}}
 \AND
 Patrick Zschech \\
 TU Dresden \\
 {\underline{patrick.zschech@tu-dresden.de}}
 \And
 Mathias Kraus \\
 University of Regensburg \\
 {\underline{mathias.kraus@ur.de}}}

\begin{document}
\maketitle
\begin{abstract}

As machine learning spreads across high-stakes domains, explainable AI helps users understand predictions. Inherently explainable models such as generalized additive models (GAMs) support this by decomposing predictions into visually understandable components. In addition to additive effects, they increasingly incorporate pairwise feature interactions to improve performance. Common GAM implementations present these interactions through separate heatmaps, requiring users to locate and add values across multiple displays. We therefore evaluate whether established information-integration principles support reading combined contributions from GAM interactions between one numerical feature and one categorical feature with few categories. In a pre-registered online between-subjects experiment with 92 participants, we compare heatmaps, line plots, and a cumulative display integrating main and interaction effects. Compared with heatmaps, cumulative displays significantly improve accuracy by 60\% and reduce completion time by 43\%. These findings provide task-specific guidance for GAM visualization design, supporting cumulative displays when users need to read combined main and interaction contributions.
\end{abstract}

\subsubsection*{Keywords:}

Explainable AI, Generalized additive models, Feature interaction, Cognitive load

\section{Introduction}

Machine learning systems increasingly support high-stakes applications, such as in healthcare, finance, and insurance. These applications are driving demand for explainable AI (XAI): methods that help users understand predictions \citep{mohseni2021survey}. Within XAI, a fundamental distinction separates post-hoc methods, which approximate explanations for opaque black-box models, from inherently explainable models, which are transparent by design \citep{zschechinherently2026}.

Generalized additive models (GAMs) represent a particularly promising inherently explainable model family because they provide mathematically traceable visual explanations by decomposing predictions into individual additive feature contributions. GAM visualizations reflect the exact model logic, especially also for unseen data \citep{kraus2024interpretable}. Despite additivity constraints, GAMs can closely approach the predictive performance of black-box models, such as neural networks or gradient boosted decision trees \citep{kruschel2026challenging}. 

Yet strict feature additivity in GAMs limits their real-world applicability \citep{lou2013accurate, molnar2025}. Consider an insurance analyst assessing why an algorithm recommends higher premiums for a 25-year-old luxury car driver: the combined risk of young age \textit{and} a high-class vehicle may far exceed what either factor predicts in isolation \citep{so2021synthetic}. However, standard GAMs cannot capture such feature interactions, thereby sacrificing predictive performance \citep{yang2021gaminet}.

These limitations were addressed by adding pairwise interaction terms alongside the individual main effects, allowing the model to capture joint effects of two features. Some well-known GAMs such as Explainable Boosting Machine (EBM) \citep{lou2013accurate} and GAMI-Net \citep{yang2021gaminet} include such pairwise interactions. Both implementations use heatmaps by default, regardless of whether the interacting features are numerical (representing quantitative values), categorical (representing distinct groups or labels), or a combination of both. This type-agnostic representation is flexible, but users must inspect the interaction heatmap alongside two main-effect plots and add the corresponding values to obtain the combined contribution for a case.

We focus on pairwise interactions between a numerical feature and a categorical feature with few categories, as this structure allows main and interaction effects to be integrated into category-specific graphs. In the car insurance example, these features could be the car's mileage and vehicle class, respectively.
We investigate whether this integrated presentation helps users read combined feature contributions more effectively. Specifically, we address two research questions: (RQ1) Which visualization approach best supports accurate and efficient reading of combined feature contributions? (RQ2) How do these approaches affect users' cognitive load and confidence during this task?

We answer these questions through a pre-registered online between-subjects experiment with 92 participants interpreting GAM predictions in a car-insurance scenario. We compare three display approaches: a heatmap baseline, a decomposed line-plot display, and a cumulative line plot. The baseline follows current practice by showing the interaction as a heatmap alongside separate main-effect plots. The decomposed line-plot display retains this structure but represents the interaction using one line per category. 

The cumulative display integrates the main and interaction effects into a single line plot. The cumulative display yielded higher accuracy, shorter completion times, lower perceived cognitive load, and higher self-reported confidence than both decomposed displays. No statistically significant difference was detected between the heatmap and line-plot conditions.

By comparing these displays, we test the established principle that presenting related information together can facilitate processing in the context of a specific GAM task \citep{chandler1991cognitive,kalyuga1998levels}. This comparison provides empirical evidence on the trade-off between directly reading combined contributions in cumulative displays and inspecting individual model components in decomposed displays. The findings inform the design of future GAM explanation interfaces.

\section{Foundations and Related Work}
\label{sec:related_work}

\subsection{Generalized Additive Models and Pairwise Interactions}
\label{subsec:gams_interactions}

GAMs provide model-level transparency through their additive structure. A model's output is a sum of shape functions, with each function describing the effect of one feature:
\begin{equation}
    f(x) = \beta_0 + f_1(x_1) + f_2(x_2) + \dots + f_m(x_m),
\end{equation}
where $\beta_0$ is the intercept and each $f_i(x_i)$ is a shape function relating feature $x_i$ to the target, commonly called the main effect of that feature \citep{lou2012intelligible, kruschel2026challenging}. Visualizing these shape functions therefore yields an exact account of how the model predicts the output \citep{caruana2015intelligible}.

While standard GAMs can model non-linear feature effects, their purely additive structure prevents them from capturing interactions between features. Consequently, they cannot represent even simple interaction patterns, such as exclusive-or (XOR) relationships, which limits their applicability in many real-world settings \citep{molnar2025}.

GAMs with pairwise interactions address this limitation while allowing two-feature effects to be examined visually. \citet{lou2013accurate} introduced pairwise interaction terms, which were later incorporated into EBM \citep{nori2019interpretml}. GAMI-Net provides a similar capability \citep{yang2021gaminet}. Both models extend the additive framework by including pairwise interaction terms alongside the individual main effects:
\begin{equation}
    f(x) = \beta_0 + \sum_{i=1}^m f_i(x_i) + \sum_{(j,k) \in K} f_{jk}(x_j, x_k),
\end{equation}
where $f_{jk}(x_j, x_k)$ captures the interaction between features $x_j$ and $x_k$ and $K$ is the set of selected feature pairs. As the number of possible feature pairs grows rapidly, such models can select interactions automatically, either using a default or a user-specified number, or allow users to select individual interactions manually \citep{nori2019interpretml}.
Each shape function is visualized over the values of its corresponding feature. A main effect $f_i(x_i)$ is typically shown as a line plot for numerical features or a bar plot for categorical features. An interaction effect $f_{jk}(x_j, x_k)$ requires a visualization that represents both features jointly.

GAMs provide transparency at the level of both individual predictions (i.e., \emph{local explainability}) and the entire model (i.e., \emph{global explainability}), helping users understand how predictions are generated \citep{du2019techniques}. Global GAM visualizations also support local explanations: users can read off each contribution at the feature values of a given case and sum these contributions with the intercept to obtain the model output on the additive scale.

\begin{figure*}[t!]
    \centering
    \includegraphics[width=\linewidth]{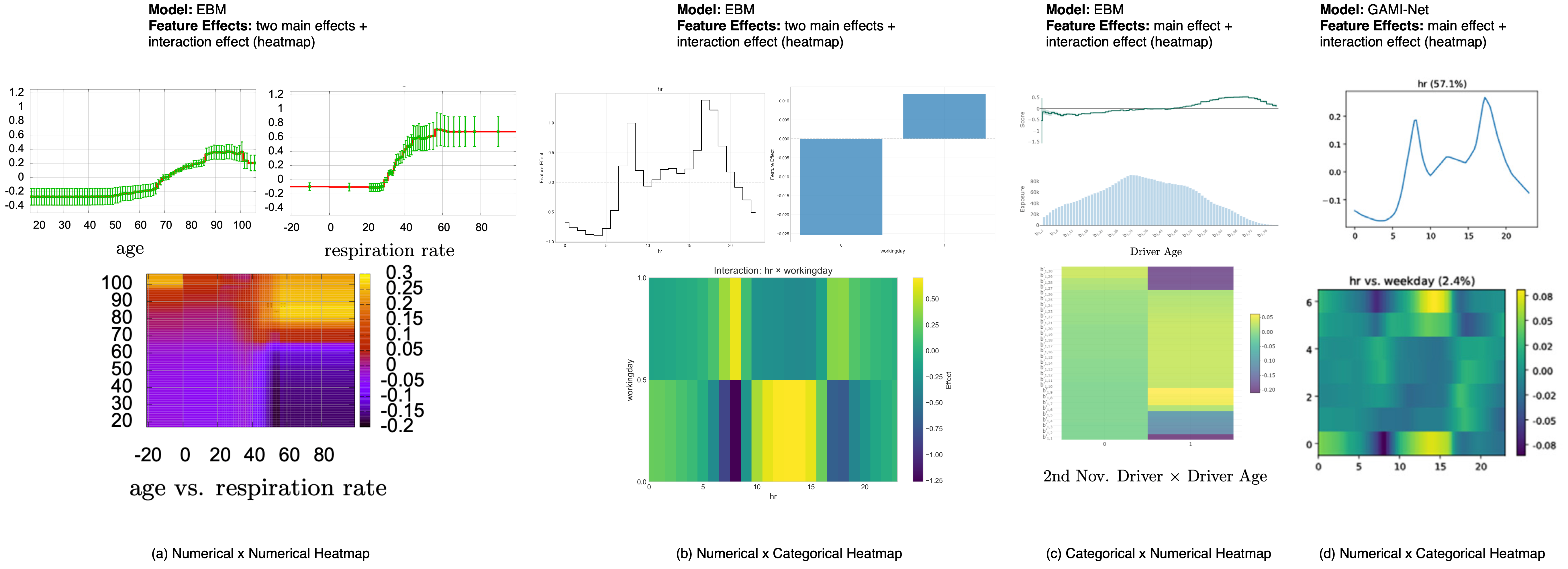}
    \caption{Typical visualizations of pairwise feature interactions in GAMs: EBM in panels~(a)--(c) and GAMI-Net in panel~(d). Main effects are shown as line, step, or bar plots. Panels~(a), (c), and~(d) are reproduced from \citet{caruana2015intelligible}, \citet{krupova2025explainable}, and \citet{yang2021gaminet}, respectively. Panel~(b) is our own visualization using data from \citet{fanaee-t_event_2014}.}
    \label{fig:common_interaction_visualizations}
\end{figure*}

\begin{figure*}[t]
    \centering
    \begin{subfigure}{\textwidth}
        \centering
        \includegraphics[width=0.28\textwidth]{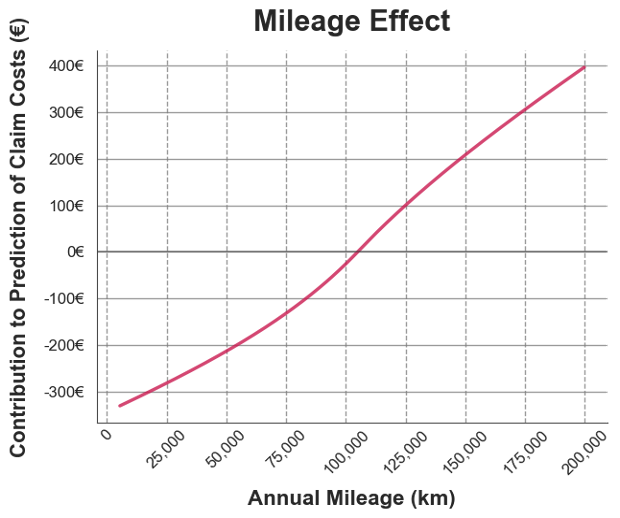}%
        \hspace{0.02\textwidth}%
        \includegraphics[width=0.28\textwidth]{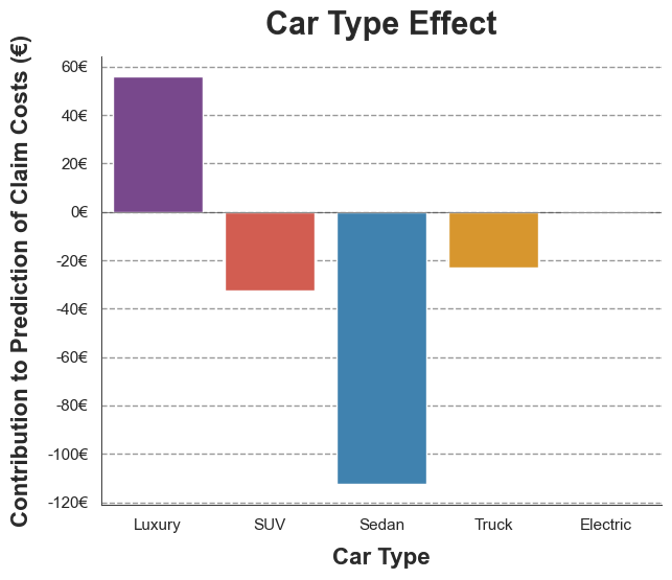}%
        \hspace{0.02\textwidth}%
        \includegraphics[width=0.28\textwidth]{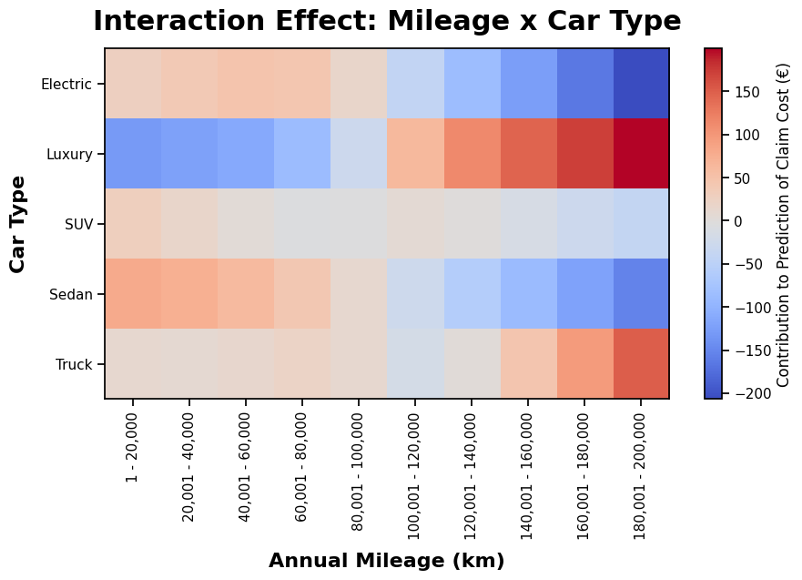}
        \caption{Heatmap condition: Three separate plots showing main effects and interaction effect (heatmap).}
        \label{fig:heatmap}
    \end{subfigure}
    \begin{subfigure}{\textwidth}
        \centering
        \includegraphics[width=0.24\textwidth]{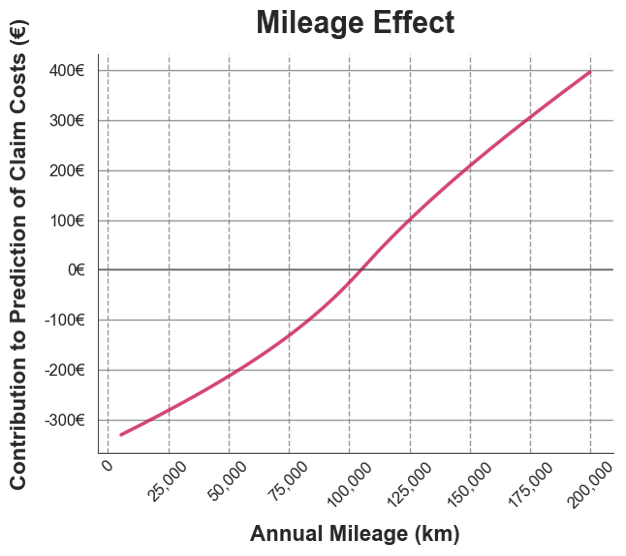}%
        \hspace{0.02\textwidth}%
        \includegraphics[width=0.24\textwidth]{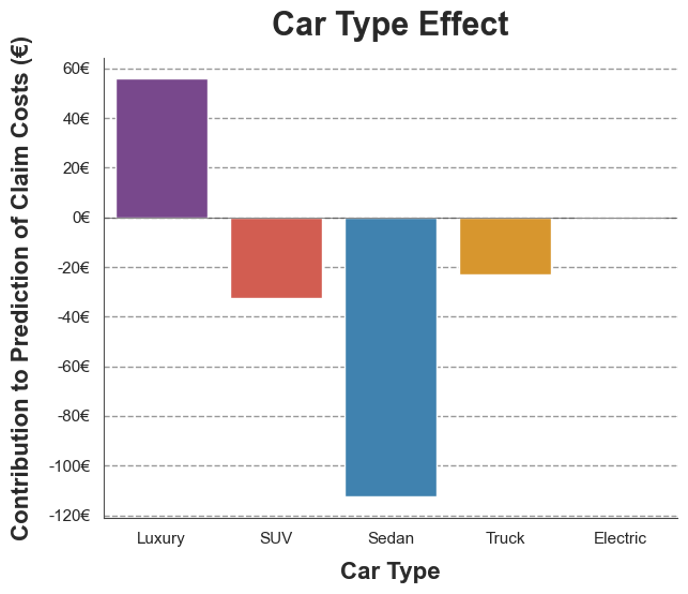}%
        \hspace{0.02\textwidth}%
        \includegraphics[width=0.36\textwidth]{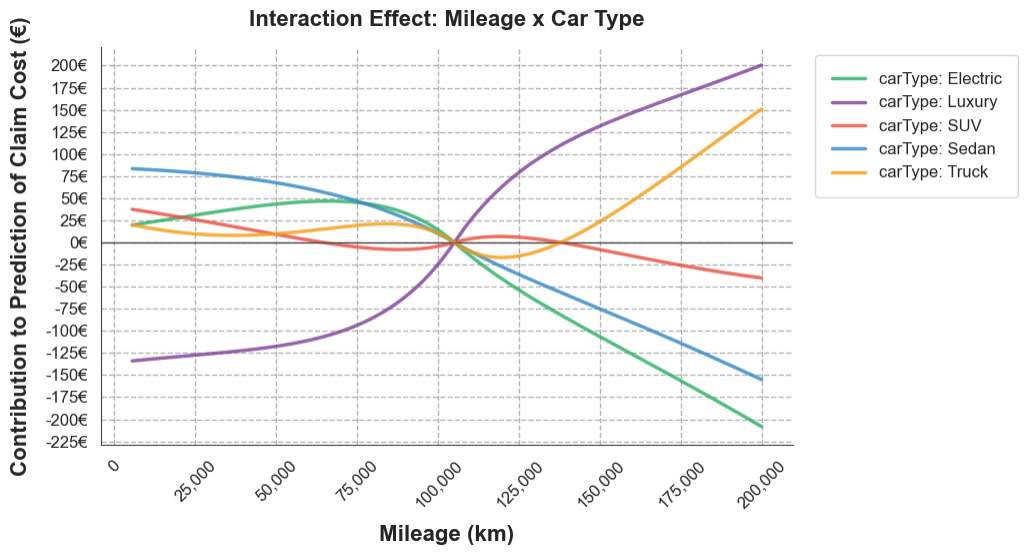}
        \caption{Line plot condition: Three separate plots showing main effects and interaction effect (multiple line plots).}
        \label{fig:lineplot}
    \end{subfigure}
    \begin{subfigure}{\textwidth}
        \centering
        \includegraphics[width=0.38\textwidth]{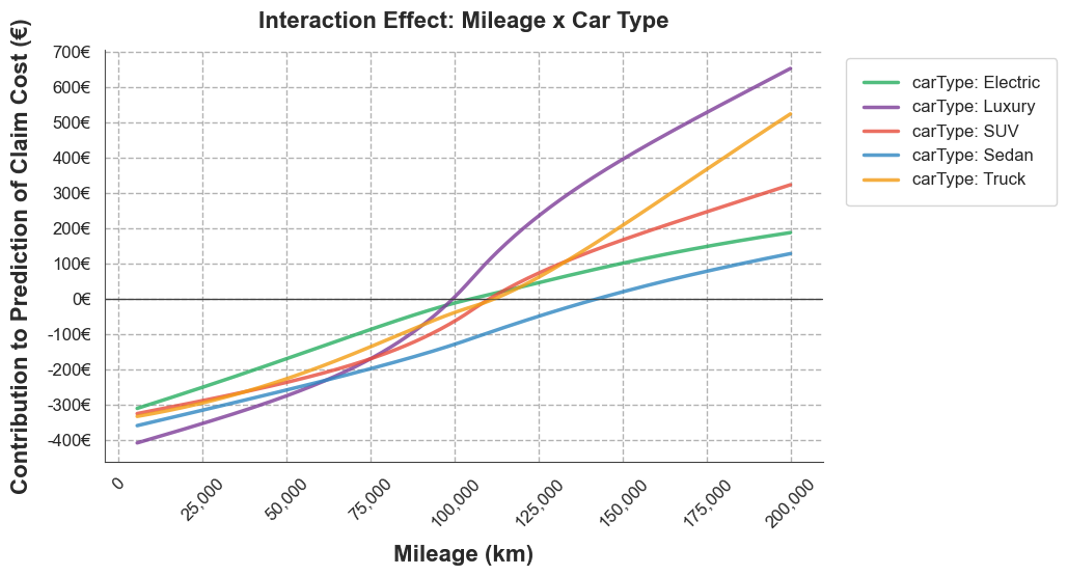}
        \caption{Cumulative condition: Single integrated plot showing combined main and interaction effects.}
        \label{fig:cumulative}
    \end{subfigure}
    \caption{Comparison of three visualization conditions for feature interaction effects.}
    \label{fig:visualization_comparison}
\end{figure*}

\subsection{Visualizing Pairwise Feature Interactions}
\label{subsec:visualization_interactions}

Figure~\ref{fig:common_interaction_visualizations} illustrates how current GAM implementations visualize pairwise interactions. EBM and GAMI-Net display selected feature pairs as heatmaps alongside separate plots for the two main effects \citep[e.g.,][]{lou2013accurate, nori2019interpretml, sudjianto2023piml, kraus2024interpretable}. This display format is used regardless of whether the features are numerical, categorical, or mixed. For the task described in Section~\ref{subsec:gams_interactions}, this flexibility comes at a cost: reading the combined contribution of an interaction and its two main effects requires locating and adding values across three separate plots.
Panel~(a) shows an interaction between two numerical features, for which a heatmap is a reasonable choice. Panels~(b) to~(d) show interactions between a numerical feature and a categorical feature with few categories. These interactions can also be visualized as one line per category in a shared coordinate system.

A cumulative display would go one step further by incorporating both main effects into these lines, allowing the combined contribution to be read directly (see Figure~\ref{fig:visualization_comparison}).
Integrating information in visual explanations is not new. For example, individual conditional expectation plots and accumulated local effects plots show how predictions vary across feature values and can be applied to black-box models \citep{goldstein2015PeekingBlackBox, apley2020visualizing}. To the best of our knowledge, however, our study is the first to examine whether separate or integrated visualizations better support reading combined contributions in intrinsically explainable models, specifically for pairwise interactions and their associated main effects in GAMs.

Visualizations let people grasp complex patterns quickly \citep{wu2021understanding}, but formats differ systematically in the cognitive effort they demand \citep{cleveland1984graphical}. Foundational research in graph cognition shows that integrating information across separate displays is especially load-inducing \citep{shah1995conceptual}, and cognitive load theory attributes such cost to \emph{extraneous} load from the presentation format rather than the \emph{intrinsic} difficulty of the task \citep{sweller2011cognitive}.
When interdependent information is presented separately, users must shift their attention between displays, retain intermediate values in working memory, and perform additional mental operations, such as summation, to combine them. Integrating this information into a single display can reduce these demands \citep{chandler1991cognitive, kalyuga1998levels}. \citet{haslam2010investigating} report similar benefits in secondary school science instruction, where integrated instructions improved task performance, reduced completion time, and lowered cognitive load.

The cumulative display directly addresses these demands by presenting the sum of the main and interaction effects in a single plot. Users can read the combined contribution directly, without retaining intermediate values or adding them across displays. We thus hypothesize that the cumulative display yields higher task accuracy and shorter completion times than the two decomposed displays (H1).

The two decomposed displays require the same lookup and addition steps but differ in how they visually encode the interaction contribution: line plots use position on a common scale, whereas heatmaps use color intensity. Because position allows more accurate value judgments than color intensity \citep{cleveland1984graphical, kraus2020assessing}, we hypothesize that the decomposed line-plot display yields higher task accuracy than the decomposed heatmap display (H2).

Confidence refers to participants' self-reported certainty about their answers. By allowing users to read the combined contribution directly, the cumulative display may make answers easier to obtain and verify, reducing uncertainty about potential lookup or addition errors. We therefore hypothesize that the cumulative display yields higher self-reported confidence than the two decomposed displays (H3).

\section{Experiment}
\label{sec:method}

\subsection{Experimental Design and Task}
\label{subsec:experimental_design}

To test our hypotheses, we conducted a pre-registered\footnote{\href{https://doi.org/10.17605/OSF.IO/UFG8K}{https://doi.org/10.17605/osf.io/ufg8k}} online between-subjects experiment with visualization type as the single experimental factor. We examined how the presentation of pairwise feature interactions affects users' ability to read combined feature contributions from global GAM explanations to form individual predictions. All participants completed the same interpretation tasks based on identical underlying model predictions. The three conditions differed in their visualization approach: two decomposed displays (heatmap and line plot) and one integrated display (cumulative), which combines the main and interaction effects in a single plot (see Figure~\ref{fig:visualization_comparison}). This design holds model complexity and domain context constant, allowing us to assess the effects of the visualization approach. The cumulative display also eliminates the need to add contributions manually, meaning that the conditions differ in both presentation format and required mental operations. Table~\ref{tab:design_dimensions} summarizes these differences.

To carry out our experiment, we chose car insurance claim prediction as a familiar task domain in which participants from diverse backgrounds could reason about risk without specialized expertise. Participants used GAM explanations to interpret predicted annual claim costs based on two interacting features: planned annual mileage (\num{5000}--\num{25000} miles; numerical) and car type (luxury, SUV, sedan, truck, electric; categorical). This interaction reflects a plausible scenario in which the relationship between mileage and claim costs may vary substantially by vehicle type. For example, predicted costs might increase more steeply with mileage for luxury cars than for sedans, while electric vehicles might follow a different pattern.
To ensure experimental control while maintaining realism, the underlying predictions were generated using a synthetic dataset mimicking a Canadian telematic car insurance dataset \citep{so2021synthetic}.

\begin{table}[t]
\centering
\caption{Design dimensions of the conditions.}
\label{tab:design_dimensions}
\resizebox{\linewidth}{!}{%
\begin{tabular}{lclll}
\toprule
Condition & Displays & Interaction & Mental sum & Components \\
\midrule
Heatmap & 3 & Color & Required & Visible \\
Line plot & 3 & Position & Required & Visible \\
Cumulative & 1 & Position & Not required & Combined \\
\bottomrule
\end{tabular}}
\end{table}

\subsection{Visualization Conditions}
\label{subsec:visualization_conditions}

Figure~\ref{fig:visualization_comparison} shows the three experimental conditions. Visual design elements, including colors and axis scales, are kept consistent where applicable to minimize differences unrelated to the presentation of main and interaction effects. The underlying mathematical relationships and numerical values are identical across conditions.

The \emph{heatmap condition} serves as the baseline and follows common practice in GAMs with pairwise interactions. The interaction is displayed as a two-dimensional \mbox{mileage $\times$ car type} heatmap, with color intensity encoding the interaction contribution. Separate plots show the main effects of mileage (line plot) and car type (bar chart). Reading the combined contribution requires locating and mentally adding values across all three plots.

The \emph{line plot condition} uses the same main-effect plots but replaces the interaction heatmap with five lines in a shared coordinate system, one per car type. Interaction contributions are thus encoded by position on a common scale rather than color intensity.

The \emph{cumulative condition} integrates both main effects and their interaction into a single line plot, with one line per car type. Each line shows the combined contribution across the full mileage range, allowing participants to read it directly without adding values across separate plots.

\subsection{Procedure}
\label{subsec:procedure}

The experiment was conducted online via SoSci Survey due to its capability to implement conditional logic, randomly assign participants, and track response times. The survey was structured into five sequential phases that train and let participants engage with the GAM tasks regardless of their level of XAI knowledge.

In \emph{Phase 1 (Introduction and Training)}, participants received an overview of the study's purpose and the car insurance prediction scenario. They were also trained in fundamental GAM concepts and main-effect interpretation, including the use of line plots for numerical features and bar charts for categorical features. Corrective feedback was provided to ensure basic competency before proceeding.

In \emph{Phase 2 (Condition-Specific Instruction)}, participants were trained to read their assigned visualizations. For the heatmap and line plot conditions, they learned the arithmetic required to combine main and interaction effects. For the cumulative condition, they learned how to read the direct values. The training ensured consistency between the theoretical explanation and the practical application of visualizations.

In \emph{Phase 3 (Main Task)}, participants completed ten interpretation tasks of increasing complexity across four task types: \textit{(i) simple value extraction} (two tasks, e.g., reading claim cost contributions for a given car type), \textit{(ii) comparison} (three tasks, e.g., identifying the car type with the lowest costs within a specified mileage range),  \textit{(iii) pattern recognition} (three tasks, e.g., identifying the car type with the steepest increase in costs), and \textit{(iv)~bounded inference} (two tasks, e.g., identifying driver types likely to face the largest premium increases). Participants could request a hint at the cost of a 50\% reduction in the bonus for that question. After each task, they rated their confidence on a 7-point Likert scale and received correctness feedback without explanations. Two attention checks were embedded after the third and seventh tasks.

In \emph{Phase 4 (Post-Task Assessment)}, participants completed the NASA-TLX cognitive load scale across six dimensions \citep{hart1988development} and perceived ease-of-use and usefulness items adapted from the Technology Acceptance Model \citep{davis1989perceived}. One attention check item was included in each of these two scales.

Finally, in \emph{Phase 5 (Completion)}, participants were informed of their earned bonus. The session lasted approximately 15 minutes. Participants remained unaware of the alternative conditions throughout the session to minimize demand characteristics.

Representative survey materials and descriptions of the interpretation tasks are provided in \emph{Online Appendix} A and B, respectively. The \emph{Full Survey Materials} provide a complete walkthrough of all three conditions. Both the \emph{Online Appendix} and \emph{Full Survey Materials} are publicly available on OSF.\footnote{\href{https://doi.org/10.17605/OSF.IO/F84QV}{https://doi.org/10.17605/osf.io/f84qv}}

\subsection{Participants}
\label{subsec:participants}

Our pre-registration specified a target sample of 90 participants. We recruited beyond this target to compensate for dropouts and attention-check failures. We recruited 122 participants through Prolific and randomly assigned them to three conditions, balancing group sizes and gender distributions. After dropping 22 participants who discontinued the study and excluding eight who failed at least one of the four attention checks, the final sample comprised 92 participants. Table~\ref{tab:participant_statistics} summarizes participant statistics. 
A sensitivity analysis indicates that this sample provides 80\% power to detect effects of $d \geq 0.67$ ($r \geq .32$) using a one-sided Wilcoxon--Mann--Whitney test at $\alpha = .05$. Further details are provided in \emph{Online Appendix} C.

To ensure data quality and linguistic clarity, participants were required to be native English speakers, at least 18 years old, with a Prolific approval rate of 98--100\% and more than 100 prior submissions. Compensation was performance-based, paying a £2.50 base plus £0.25 per correct answer, up to £5.00. All participants provided informed consent and could withdraw at any time.

\begin{table}[h!]
\centering
\caption{Participant statistics by visualization condition.}
\resizebox{\linewidth}{!}{
\begin{tabular}{lccccc}
\toprule
Condition & Dropouts & Excluded & Final & \% Female & Age ($M \pm SD$) \\
\midrule
Heatmap & 8 & 1 & 30 & 56.7 & 34.3 $\pm$ 11.9 \\
Line Plot & 8 & 4 & 30 & 50.0 & 39.6 $\pm$ 15.4 \\
Cumulative & 6 & 3 & 32 & 43.8 & 39.8 $\pm$ 13.0 \\
\midrule
Total   & 22 & 8 & 92 & 50.0 & 38.0 $\pm$ 13.6 \\
\bottomrule
\end{tabular}
}
\label{tab:participant_statistics}
\end{table}

Participation was remote and unsupervised. We did not control screen size, viewing conditions, or interruptions, and recorded completion times may therefore include periods of inactivity. The attention checks and exclusion criteria help identify inattentive participation but cannot rule out such periods.

\subsection{Measures and Analysis}
\label{subsec:measures_analysis}

The seven dependent variables capture objective performance and subjective experience. As \emph{primary measures}, we recorded (i) task accuracy (the proportion of correct responses across the ten tasks), (ii) task completion time (seconds per task, averaged for each participant), (iii) self-reported confidence (rated after each task on a 7-point Likert scale, with higher scores indicating greater confidence), and (iv) hint usage (the total number of hints requested, ranging from 0 to 10). As \emph{secondary measures}, we assessed (v) perceived cognitive load using the NASA-TLX \citep{hart1988development}, and (vi) perceived ease of use and (vii) perceived usefulness using items adapted from the Technology Acceptance Model \citep{davis1989perceived}.

Following our pre-registered analysis plan, we employed Shapiro-Wilk tests that confirmed our primary measures violated normality assumptions across multiple treatment conditions (e.g., line plot condition: $W = 0.905$, $p = 0.012$; cumulative condition: $W = 0.911$, $p = 0.012$). Consequently, we employed non-parametric statistical methods throughout our analysis \citep{hollander2013nonparametric}.

For overall condition comparisons, we used Kruskal--Wallis $H$-tests. When a significant overall effect emerged, we ran planned pairwise comparisons with Mann--Whitney $U$-tests, guided by the directional predictions stated in our pre-registration and in Section~\ref{subsec:visualization_interactions}.

These confirmatory tests concern our primary performance measures. Hint usage, cognitive load, ease of use, and usefulness carried no directional predictions and were examined as exploratory analyses using the same procedure. Because the confirmatory comparisons are few, directional, and pre-registered, we report them without a family-wise correction and treat them as descriptive. Effect sizes were calculated as $r = |z|/\sqrt{n_1+n_2}$, with $z$ derived from the $U$ statistic, and interpreted as small ($r \geq 0.1$), medium ($r \geq 0.3$), and large ($r \geq 0.5$) \citep{cohen1992power}. Where a pre-registered comparison does not reach significance, we additionally report a 95\% confidence interval for the difference, since an effect size alone is uninformative in that case.

\section{Results}
\label{sec:results}

We first present the primary measures (task accuracy, completion time, and confidence) for which we pre-registered hypotheses, together with hint usage as another confidence indicator. The secondary measures are presented in an exploratory manner, following the same statistical reporting. Table~\ref{tab:results_summary} shows all seven measures across the three visualization conditions.

\begin{table*}[t!]
\centering
\caption{Summary of results across all seven measures. For each measure we report the condition means, the Kruskal--Wallis test, and the pairwise Mann--Whitney $U$ post-hoc comparisons with effect size $r$. The best (significantly superior) mean per measure is set in bold. Significance: $^{***}p<.001$; unmarked $p$-values are non-significant ($p>.05$).}

\label{tab:results_summary}
\resizebox{\textwidth}{!}{%
\begin{tabular}{l ccc cc ccc ccc c}
\toprule
 & \multicolumn{3}{l}{Mean ($M$) by condition} & \multicolumn{2}{l}{Kruskal--Wallis} & \multicolumn{3}{l}{Cumulative vs.\ Heatmap} & \multicolumn{3}{l}{Cumulative vs.\ Line-Plot} & \multicolumn{1}{l}{\shortstack{Heatmap vs.\\ Line-Plot}} \\
\cmidrule(lr){2-4} \cmidrule(lr){5-6} \cmidrule(lr){7-9} \cmidrule(lr){10-12} \cmidrule(lr){13-13}
Measure & Heatmap & Line Plot & Cumulative & $H$ & $p$ & $U$ & $p$ & $r$ & $U$ & $p$ & $r$ & $p$ \\
\midrule
\multicolumn{13}{l}{\textsc{Primary measures}}\\
\hspace{0.6em}Accuracy          & 0.55  & 0.54  & \textbf{0.88}  & 41.18 & ${<}.001^{***}$ & 855.0 & ${<}.001^{***}$ & .671 & 877.5 & ${<}.001^{***}$ & .711 & .500 \\
\hspace{0.6em}Response time (s) & 66.17 & 69.57 & \textbf{38.05} & 23.92 & ${<}.001^{***}$ & 178.0 & ${<}.001^{***}$ & .540 & 185.5 & ${<}.001^{***}$ & .527 & .512 \\
\hspace{0.6em}Confidence        & 5.10  & 4.91  & \textbf{6.09}  & 16.23 & ${<}.001^{***}$ & 701.0 & ${<}.001^{***}$ & .395 & 743.5 & ${<}.001^{***}$ & .471 & .492 \\
\hspace{0.6em}Hint usage        & 0.47  & 0.57  & 0.34           & 3.34  & .188            & ---   & ---             & ---  & ---   & ---             & ---  & ---  \\
\addlinespace[2pt]
\multicolumn{13}{l}{\textsc{Secondary measures}}\\
\hspace{0.6em}NASA-TLX          & 4.42  & 4.25  & \textbf{2.90}  & 31.94 & ${<}.001^{***}$ & 125.0 & ${<}.001^{***}$ & .635 & 151.5 & ${<}.001^{***}$ & .588 & .440 \\
\hspace{0.6em}Ease of use       & 4.35  & 4.63  & \textbf{6.05}  & 31.02 & ${<}.001^{***}$ & 817.0 & ${<}.001^{***}$ & .653 & 791.5 & ${<}.001^{***}$ & .557 & .548 \\
\hspace{0.6em}Usefulness        & 5.13  & 5.14  & \textbf{6.28}  & 21.40 & ${<}.001^{***}$ & 782.0 & ${<}.001^{***}$ & .540 & 691.5 & ${<}.001^{***}$ & .378 & .791 \\
\bottomrule
\end{tabular}%
}
\end{table*}

\begin{figure}[h]
    \centering
    \begin{subfigure}[b]{0.75\linewidth}
        \centering
        \includegraphics[width=\linewidth]{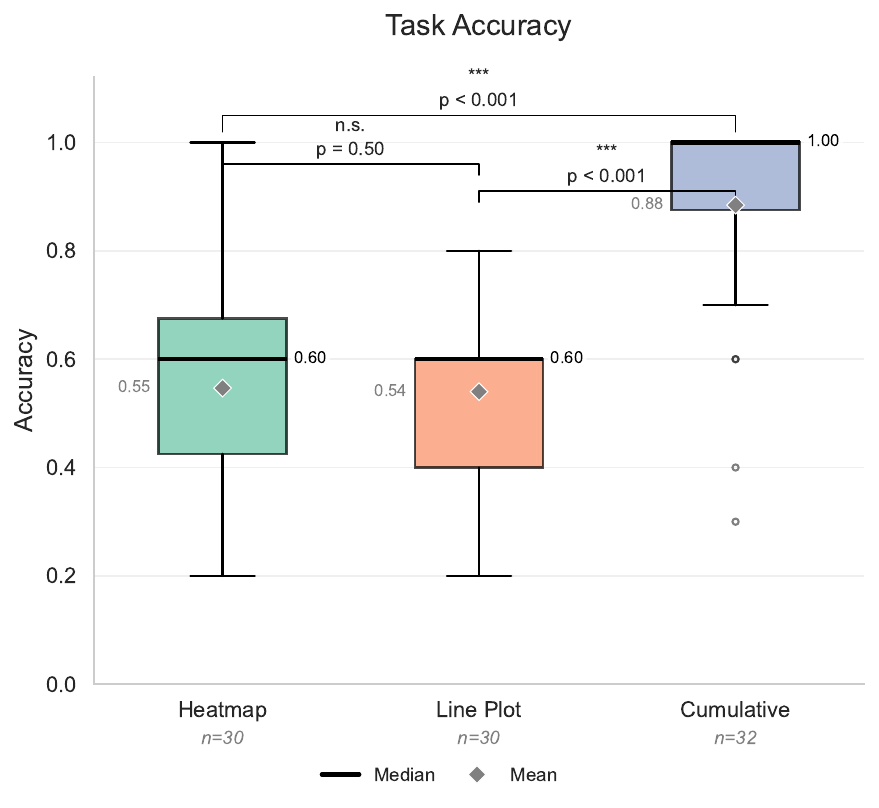}
        \caption{Task accuracy (higher is better).}
        \label{subfig:analysis_accuracy}
    \end{subfigure}
    \hfill
    \begin{subfigure}[b]{0.75\linewidth}
        \centering
        \includegraphics[width=\linewidth]{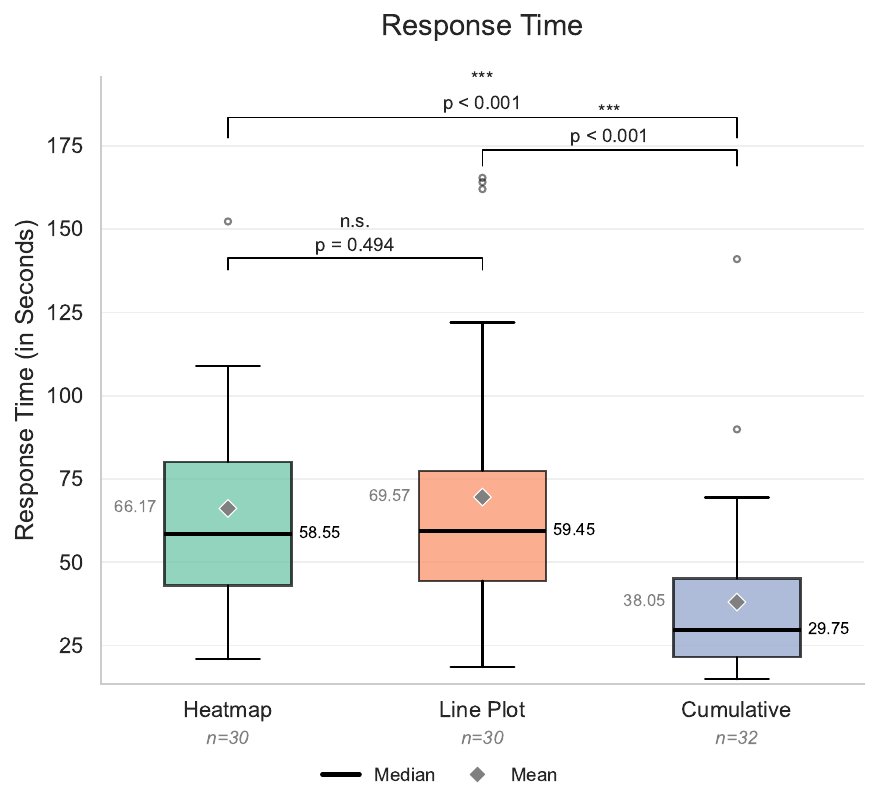}
        \caption{Response time in seconds (lower is better).}
        \label{subfig:analysis_response_time}
    \end{subfigure}
    \caption{Task performance measures (significance levels: *** $p < 0.001$, ** $p < 0.01$, * $p < 0.05$; n.s.: not significant ($p \geq 0.05$).}
    \label{fig:analysis_accuracy_and_response_time}
\end{figure}

The cumulative visualization yields higher task accuracy ($M = 0.88$) than the heatmap ($M = 0.55$) and line plot ($M = 0.54$), alongside shorter completion times ($M = 38.05$\,s vs.\ $66.17$\,s and $69.57$\,s, respectively). Both differences are significant, with large effect sizes. The two decomposed conditions do not differ significantly on either measure (see Table~\ref{tab:results_summary} and Figure~\ref{fig:analysis_accuracy_and_response_time}). These findings are consistent with cognitive load theory: allowing users to read combined contributions directly may reduce the extraneous cognitive load associated with retaining and adding values across separate displays \citep{sweller1994cognitive}.

Confidence follows the same pattern, peaking in the cumulative condition ($M = 6.09$ vs.\ $5.10$ and $4.91$; cf. Table~\ref{tab:results_summary}). Hint usage remains low across all conditions ($M \leq 0.57$ of ten available hints),  with no significant differences between them. The bonus penalty may have discouraged hint requests, limiting their value as an indicator of participants' need for assistance.

These primary-measure results confirm our hypotheses that the cumulative design improves accuracy and response time (H1) and raises confidence (H3). They do not support H2, since the line plot condition is not significantly different from the heatmap.
All confirmed effects exceed the detectable bound reported in Section~\ref{subsec:participants} ($r \geq .38$ vs.\ $r \geq .32$). The heatmap versus line-plot comparison is not informative about effects below that bound: for accuracy, the mean difference between the two decomposed displays is $-.01$, with a 95\% confidence interval at $[-.10, .08]$, so the data are consistent with a small advantage in either direction.

The secondary measures extend and confirm our findings. 
Perceived cognitive load (NASA-TLX) is substantially lower for the cumulative visualization ($M = 2.90$ vs.\ $4.42$ and $4.25$; 34\% and 32\% reductions), consistent with fragmented displays imposing extraneous load by forcing users to hold several representations in mind at once \citep{sweller1994cognitive, carswell1993stimulus}. Participants also rate the cumulative design as easier to use ($M = 6.05$ vs.\ $4.35$ and $4.63$) and more useful ($M = 6.28$ vs.\ $5.13$ and $5.14$). As with the primary measures, every advantage over the two baselines is significant with medium-to-large effects, while the heatmap and line plot again do not differ significantly (cf. Table~\ref{tab:results_summary}).
Supplementary result figures visualizing the statistical results can be found in \emph{Online Appendix} D.

All significant differences favor the cumulative visualization, with no significant differences between the two decomposed approaches. The exploratory usability measures also align with the confirmatory performance measures. Together, these findings suggest that integrating main and interaction effects into a single cumulative display supports more accurate, faster, and more confident reading of combined contributions in the examined task.

\section{Discussion}
\label{sec:discussion}

This study examined how visualization design affects users' ability to read combined contributions of main and pairwise interaction effects in GAMs. Compared with the heatmap condition, participants using the cumulative display achieved 60\% higher accuracy and completed tasks 43\% faster. They also reported 34\% lower cognitive load, greater confidence, and better usability. No significant differences were detected between the heatmap and line plot.

These findings demonstrate benefits for reading combined contributions but do not establish whether users better understand the interaction itself. The display types may therefore serve different goals: cumulative displays simplify reading combined values, whereas decomposed displays allow users to inspect the individual main and interaction effects. These results have several implications for the design of XAI systems and GAM explanation interfaces.

\subsection{Theoretical and Practical Implications}
\label{subsec:implications}

Common XAI approaches for pairwise feature interactions in GAMs have relied on generic displays that do not account for feature type. Our findings suggest that these displays are less effective for reading combined contributions in the examined setting. Consistent with cognitive load theory \citep{sweller1994cognitive, carswell1993stimulus}, reading and mentally adding values across separate displays may impose extraneous cognitive load. Integrating main and interaction effects into a cumulative line plot substantially improved task performance by allowing users to read combined contributions directly. Although position on a common scale can support accurate value judgments \citep{cleveland1984graphical}, the absence of significant differences between the decomposed heatmap and line plot suggests that changing the visual encoding alone was insufficient to produce detectable improvements in this task.

From a practical perspective, our findings highlight an underexplored aspect of current GAM visualization practices. While substantial technical advances have improved GAM modeling capabilities \citep{agarwal2021neural, kraus2024interpretable, yang2021gaminet}, visualization approaches for pairwise feature interactions have received comparatively little attention, with implementations defaulting to generic heatmaps regardless of feature type. Integrating main and interaction effects into a cumulative display suited to the feature types improved how accurately and quickly users read combined contributions. This suggests that the human-facing side of GAM implementations deserves more attention. We argue that this matters for adoption, since hard-to-read explanations reduce the practical benefits of explainable models \citep{zschechinherently2026, rudin2019stop}. Future GAM implementations should treat visualization as a core part of model explanation and offer displays tailored to feature types and user tasks.

For explanation interfaces more generally, our results speak to a trade-off between completeness and effort. The decomposed displays show every component the model uses, which is more information; the cumulative display shows less but makes the quantity users actually needed directly readable. Since the reading task and the transparency goal pull in different directions, a single default serves neither well. A practical response is to present the cumulative display for reading combined contributions while keeping the decomposed effects available for inspecting how the interaction itself behaves.

The underlying principle is not specific to XAI: reducing the need to mentally integrate information across displays can help in many settings \citep[e.g.,][]{chandler1991cognitive, haslam2010investigating}. What makes it consequential here is what the displays contain. Because GAM shape plots directly represent exact model components rather than approximating them, misreading a plot can lead to a misunderstanding of the prediction model itself. A faithful explanation therefore does not, by itself, ensure accurate interpretation. For information systems research on human-centered XAI, this suggests that the presentation of an explanation deserves the same attention as its faithfulness.

More broadly, when the task requires reading combined contributions and the feature types permit it, practitioners should consider cumulative displays that remove the need for mental arithmetic. This applies particularly to interactions between a numerical feature and a categorical feature with few categories. To support adoption, we provide an open-source implementation of these cumulative visualization designs for a GAM by \citet{kraus2024interpretable} on GitHub.\footnote{\href{https://github.com/MaximilianVeitl/igann-it}{https://github.com/MaximilianVeitl/igann-it}}

\subsection{Limitations and Future Work}
\label{subsec:limitations}

Several scope decisions limit the generalizability of our findings. We examined pairwise interactions between a numerical feature and a categorical feature with five categories, for which one line per category remains legible. Interactions involving categorical features with more categories, two numerical features, or non-monotone or crossing effects may require different visualization designs. We also focused on static displays of relatively simple GAM explanations in an accessible car insurance task that emphasized graph reading rather than domain expertise.

These boundaries suggest several directions for future work. Further studies should examine whether the benefits of cumulative displays extend to more complex interaction patterns, interactive exploration, and larger models with many interacting features, and whether combining a cumulative overview with access to decomposed effects supports both reading and understanding. Evaluation in high-stakes settings, where interpretation errors have practical consequences \citep{sivaraman2023ignore}, would also help establish how well these findings transfer to domain-specific decisions. A central question is whether the observed information-integration advantage persists as model complexity and task demands increase.

\section{Conclusion}
\label{sec:conclusion}

GAMs have grown more capable, but the visual presentation of their pairwise feature interactions has not kept pace. In a pre-registered online experiment, we examined users' ability to read combined feature contributions from static visualizations of interactions between one numerical feature and one categorical feature with few categories. We used synthetic data modeled on a real-world car insurance dataset. A cumulative display improved reading accuracy and speed compared with two decomposed displays, while no statistically significant differences were detected between the heatmap and decomposed line plot. These findings support integrating main and interaction effects to simplify reading combined contributions. Whether this also improves users' understanding of the interaction itself remains an open question.



\printbibliography

\end{document}